\pdfoutput=1
\documentclass[11pt]{article}
\usepackage[margin=1in]{geometry}
\usepackage[T1]{fontenc}
\usepackage{lmodern}
\usepackage{microtype}
\usepackage{amsmath}
\usepackage{graphicx}
\usepackage{placeins}
\usepackage{booktabs}
\usepackage{xcolor}
\usepackage{caption}
\usepackage{tikz}
\usetikzlibrary{positioning,arrows.meta}
\usepackage[numbers,sort&compress]{natbib}
\usepackage[colorlinks=true,linkcolor=black,citecolor=blue!50!black,urlcolor=blue!50!black]{hyperref}
\newcommand{\origDice}{0.806}
\newcommand{\origNSD}{0.933}
\newcommand{\origParams}{49.1}

\newcommand{\origTimeMed}{13.5}

\newcommand{\origMemMax}{5.04}

\newcommand{\fullDice}{0.930}
\newcommand{\fullNSD}{0.957}
\newcommand{\fullNSDfine}{0.942}
\newcommand{\fullTimeMed}{86}
\newcommand{\fullMemMax}{9.01}

\newcommand{\propParams}{4.2}
\newcommand{\propIters}{90{,}000}
\newcommand{\propDice}{0.812}
\newcommand{\propNSD}{0.902}

\newcommand{\propTimeMed}{0.55}

\newcommand{\propMemMax}{1.03}
\newcommand{\propDiceDiff}{$+0.005$}
\newcommand{\propDiceCI}{$-0.002$ to $0.012$}
\newcommand{\propNSDDiff}{$-0.031$}
\newcommand{\propNSDCI}{$-0.039$ to $-0.024$}
\newcommand{\propTrainHours}{approximately 11}

\newcommand{\fineParams}{4.26}
\newcommand{\fineDice}{0.842}
\newcommand{\fineNSD}{0.907}
\newcommand{\fineNSDfine}{0.854}
\newcommand{\fineTimeMed}{0.67}
\newcommand{\fineMemMax}{1.86}

\newcommand{\webFile}{17}

\title{SegLite-CT: Resource-Efficient Whole-Body CT Segmentation}

\author{Alan McMillan\\[2pt]
\small Departments of Radiology and Medical Physics, University of Wisconsin--Madison, Madison, WI, USA}

\date{}

\begin{document}
\maketitle

\medskip
\noindent\textbf{Summary statement:} A network with \propParams{} million parameters segmented 117
structures in CT in under 1 second on a GPU, was non-inferior in Dice to the TotalSegmentator 3 mm model, and
ran in a web browser on a laptop and a mobile phone without uploading images to a remote server.

\medskip
\noindent\textbf{Key Points}
\begin{itemize}\setlength\itemsep{0pt}
\item On 89 test examinations, the compact network was non-inferior to the TotalSegmentator 3 mm model in
Dice (\propDice{} vs \origDice{}; difference, \propDiceDiff{}; 95\% CI: \propDiceCI{}) but not in
normalized surface Dice (\propNSD{} vs \origNSD{}).
\item It had \propParams{} million parameters (vs \origParams{} million) and took a median of
\propTimeMed{} s (vs \origTimeMed{} s) and at most \propMemMax{} GB of GPU memory (vs \origMemMax{} GB)
per examination; a 24{,}000-parameter stage for 1.5 mm output raised Dice to \fineDice{} in
\fineTimeMed{} s, which remained below the TotalSegmentator 1.5 mm configuration (\fullDice{} in
\fullTimeMed{} s).
\item On 489 local CT examinations scored against TotalSegmentator 1.5 mm, the compact 3 mm
network was non-inferior to the TotalSegmentator 3 mm model in Dice (0.804 vs 0.821) but not in
normalized surface Dice (0.872 vs 0.920).
\item Without a GPU it took a median of 7.8 s per examination on a server processor (vs 38.8 s), and
8.2 s in a web browser on a mobile phone. Its label maps differed from those of the reference
implementation in 0.009\% of voxels on the 89 test examinations.
\end{itemize}

\noindent\textbf{Abbreviations:} NSD = normalized surface Dice

\begin{abstract}
\noindent\textbf{Purpose:} To develop a compact dilated-convolution network (SegLite-CT) for segmentation of 117
structures in CT that runs rapidly without a GPU, including in a web browser, and to compare it with
TotalSegmentator.

\noindent\textbf{Materials and Methods:} This retrospective study used the public TotalSegmentator CT dataset
(1228 examinations, 89 for testing) and 489 local CT examinations. Dice and
normalized surface Dice (NSD) of the 3 mm SegLite-CT network and a variant with a 1.5 mm stage were computed on the
test dataset and, against the TotalSegmentator 1.5 mm output, on the local cohort. Execution time was measured
on a GPU, on a CPU, and in a web browser. Comparisons used a Wilcoxon signed-rank
test (non-inferiority margin, 0.02).

\noindent\textbf{Results:} The SegLite-CT 3 mm network (\propParams{} million parameters)
achieved Dice \propDice{} versus \origDice{} for TotalSegmentator 3 mm (difference, \propDiceDiff{};
95\% CI: \propDiceCI{}; non-inferior, $P < .001$) and NSD \propNSD{} versus \origNSD{} (non-inferiority
not shown), in a median of \propTimeMed{} s versus \origTimeMed{} s on the GPU and 7.8 s versus 38.8 s
without it. With the 1.5 mm stage, Dice was \fineDice{} in \fineTimeMed{} s (TotalSegmentator 1.5 mm,
\fullDice{} in \fullTimeMed{} s). In a browser on a mobile phone it took 8.2 s, and label maps differed from the reference in 0.009\% of voxels. On the local cohort, SegLite-CT 3 mm
was non-inferior in Dice (0.804 vs 0.821).

\noindent\textbf{Conclusion:} SegLite-CT was non-inferior to the TotalSegmentator 3 mm model in Dice, with
lower boundary accuracy, in approximately 0.04 times the time, and ran in a web browser on a
mobile phone.
\end{abstract}

\section{Introduction}

Whole-body segmentation of CT is now a routine preprocessing step: it supplies the organ, muscle, fat, and
bone measurements used for opportunistic screening \cite{pickhardt2020,haubold2023}, the organs at risk
for radiotherapy planning \cite{erdur2024}, and segmentations over which other downstream applications operate. TotalSegmentator
made such labeling practical by releasing models with the data on which they
were trained \cite{wasserthal2023}, but the models are 3D U-Nets configured by nnU-Net \cite{isensee2021}
and applied across a sliding window. The default 1.5 mm configuration runs five networks with 443 million parameters in total, and even the 3 mm
model requires several gigabytes of GPU memory and tens of seconds per examination on a mid-range GPU.

Subsequent work has mostly moved toward even larger models, from U-Nets scaled past one billion parameters
\cite{huang2023stunet} to universal and promptable models \cite{liu2023clip,he2025vista3d}, although newer
architectures rarely improve on a well-configured U-Net in accuracy \cite{isensee2024}. Efficiency has
been studied chiefly for abdominal organs \cite{ma2022flare,zhao2023light}. Dilated convolutions provide the receptive field that anatomic labeling requires
without a deep encoder--decoder \cite{yu2016,chen2018}, and compact dilated networks were proposed early
for volumetric brain segmentation \cite{li2017,kamnitsas2017}, where a network of this kind has been run
entirely within a web browser \cite{masoud2023brainchop}; whether such a design is adequate for 117
structures across the whole body has not yet been studied. As a result, whole-body labels are typically computed only where a
suitable GPU is available: examinations must be sent to a server or a dedicated workstation, which adds
installation, cost, and transfer of patient images, and puts the labels out of reach of users with a
laptop or a browser alone.

The purpose of this study was to develop a compact dilated-convolution network for segmentation of 117
structures in CT that runs on hardware without a dedicated GPU, including within a web browser on the
user's own device, and to compare its accuracy, time, and memory with those of the TotalSegmentator 3 mm
and 1.5 mm models.

\section{Materials and Methods}

This retrospective study used a publicly available, de-identified dataset and a local cohort, for which the
institutional review board approved the study and granted a waiver of informed consent and of Health
Insurance Portability and Accountability Act authorization. It is reported according to the
Checklist for Artificial Intelligence in Medical Imaging \cite{tejani2024}. Extended methods are provided as
Supplementary Material.

\subsection{Dataset}

We used version 2.0.1 of the TotalSegmentator CT dataset \cite{tsdataset,wasserthal2023}: 1228 CT
examinations with reference labels for 117 structures at 1.5 mm isotropic resolution, with the published
partition (1082 training, 57 validation, and 89 test examinations; Table~\ref{tab:data}). All model
selection used the validation partition.

\begin{table}[tbp]
\centering
\caption{Characteristics of the examinations in each partition of the TotalSegmentator CT dataset
(version 2.0.1), from the metadata distributed with the dataset. Age is mean $\pm$ SD.}
\label{tab:data}
\small
\begin{tabular}{lccc}
\toprule
 & Training & Validation & Test \\
\midrule
Examinations & 1082 & 57 & 89 \\
Age (y) & $63.4 \pm 14.8$ & $64.4 \pm 15.2$ & $62.4 \pm 16.8$\textsuperscript{a} \\
Sex (male / female / not recorded) & 636 / 445 / 1 & 34 / 23 / 0 & 46 / 42 / 1 \\
Manufacturer & & & \\
\quad Siemens & 971 & 56 & 58 \\
\quad Philips & 68 & 0 & 6 \\
\quad GE & 43 & 1 & 9 \\
\quad Not recorded & 0 & 0 & 16 \\
Contributing sites (codes) & 9 & 5 & 9 \\
\bottomrule
\multicolumn{4}{l}{\footnotesize \textsuperscript{a}Age was recorded for 88 of 89 examinations.}
\end{tabular}
\end{table}

\subsection{Networks}

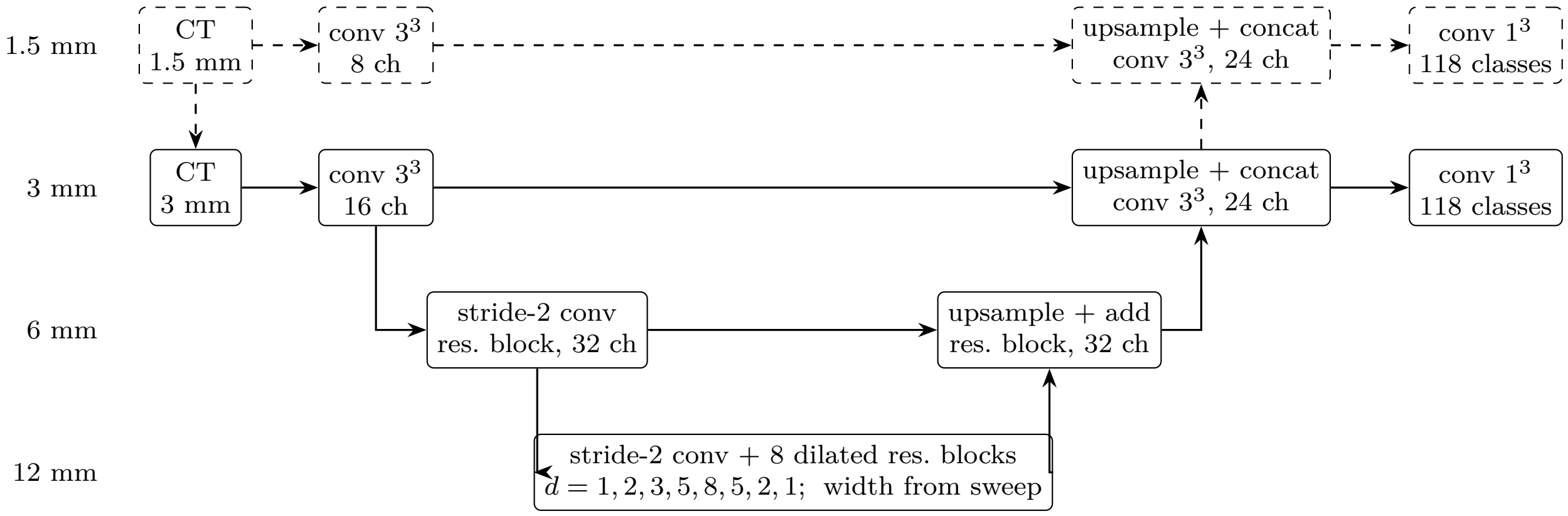
\begin{figure}[tbp]
\centering
\begin{tikzpicture}[font=\scriptsize,
  blk/.style={draw, rounded corners=2pt, minimum height=8mm, align=center, inner sep=3pt},
  new/.style={blk, dashed},
  arr/.style={-{Stealth[length=2mm]}, semithick}]
\node[new] (fin)   at (0.0, 1.5)  {CT\\1.5 mm};
\node[new] (fstem) at (1.9, 1.5)  {conv $3^3$\\8 ch};
\node[new] (fhead) at (10.6, 1.5) {upsample + concat\\conv $3^3$, 24 ch};
\node[new] (fcls)  at (13.6, 1.5) {conv $1^3$\\118 classes};
\node[blk] (in)    at (0.0, 0.0)  {CT\\3 mm};
\node[blk] (stem)  at (1.9, 0.0)  {conv $3^3$\\16 ch};
\node[blk] (head)  at (10.6, 0.0) {upsample + concat\\conv $3^3$, 24 ch};
\node[blk] (cls)   at (13.6, 0.0) {conv $1^3$\\118 classes};
\node[blk] (enc)   at (3.6, -1.5) {stride-2 conv\\res.\ block, 32 ch};
\node[blk] (dec)   at (9.0, -1.5) {upsample + add\\res.\ block, 32 ch};
\node[blk] (trunk) at (6.3, -3.0) {stride-2 conv + 8 dilated res.\ blocks\\
  $d = 1,2,3,5,8,5,2,1$;\; width from sweep};
\draw[arr] (in) -- (stem);
\draw[arr] (stem) -- (head);
\draw[arr] (head) -- (cls);
\draw[arr] (stem.south) |- (enc.west);
\draw[arr] (enc) -- (dec);
\draw[arr] (enc.south) |- (trunk.west);
\draw[arr] (trunk.east) -| (dec.south);
\draw[arr] (dec.east) -| (head.south);
\draw[arr, dashed] (fin) -- (fstem);
\draw[arr, dashed] (fstem) -- (fhead);
\draw[arr, dashed] (fhead) -- (fcls);
\draw[arr, dashed] (head) -- (fhead);
\draw[arr, dashed] (fin) -- (in);
\node[anchor=east] at (-0.9, 1.5)  {1.5 mm};
\node[anchor=east] at (-0.9, 0.0)  {3 mm};
\node[anchor=east] at (-0.9, -1.5) {6 mm};
\node[anchor=east] at (-0.9, -3.0) {12 mm};
\end{tikzpicture}
\caption{Network architecture. Solid boxes are the 3 mm network; rows correspond to its full, one-half,
and one-quarter resolution. Every convolution in it except the classifier is followed by instance
normalization and a leaky rectified linear unit. Dashed boxes are the 1.5 mm detail stage, which has no
normalization layers and replaces the 3 mm classifier at inference. The classifiers are linear and are
kept separate from the feature extractors so that they can be evaluated on slabs or on interpolated
features. ch = channels, conv = convolution, $d$ = dilation rate, res.\ = residual.}
\label{fig:arch}
\end{figure}

The 3 mm dilated-convolution network, SegLite-CT (Fig.~\ref{fig:arch}), has one convolution at 3 mm, one residual
block at 6 mm, and a trunk of eight dilated residual blocks at 12 mm, followed by two upsampling steps
and a linear classifier for 118 classes. Because the classifier is linear, the loss and the output are
computed in slabs, and labels are returned to the native grid by classifying interpolated features only
at label boundaries; no 118-channel volume is stored, and each examination is processed in one pass. The
networks are applied to the bounding box of the body, and their normalization layers use the
statistics of the whole volume. The SegLite-CT 1.5 mm network adds a detail stage of two convolutions
(24{,}000 parameters) to the trained 3 mm network (Appendices~\ref{app:arch} to~\ref{app:fine}).

\subsection{Training and Selection of the Trunk Width}

Networks were trained from scratch on the reference labels with cross-entropy and soft Dice losses as well as a
centerline Dice term for vessels \cite{shit2021}, using AdamW \cite{loshchilov2019}. No teacher model,
pretrained weights, or additional data were used (Appendix~\ref{app:training}). Networks with 64, 96,
128, and 160 trunk channels were trained to 30{,}000 iterations, and the narrowest width within 0.01 of
the highest validation Dice was trained to completion (Appendix~\ref{app:sweep}).

\subsection{Comparators}

The comparators were the 3 mm model (option \texttt{fast}) and the default 1.5 mm configuration of
TotalSegmentator version 2.18.0, run with default settings.

\subsection{Evaluation}

Models were evaluated on the 89 test examinations at native resolution with the Dice coefficient and the
normalized surface Dice (NSD) \cite{nikolov2021,maierhein2024} at a tolerance of 3 mm (and of 1.5 mm for
the 1.5 mm models), averaged over the examinations in which a structure is present and then over the 117
structures. Time and peak memory per examination were measured end to end on one 12 GB GPU (TITAN V;
Nvidia) and, with the GPU disabled, on a 16-core server processor (Xeon Silver 4110; Intel)
(Appendix~\ref{app:cpu}). The effect of the field of view was tested by padding the test examinations
with air to 700 mm, with and without crop of the body (Appendix~\ref{app:ablation}).

\subsection{Browser Implementation}

The SegLite-CT 3 mm network was implemented as a static web page that executes the network with ONNX Runtime Web
and processes NIfTI and DICOM CT images on the user's device, without contact with any server
(Appendix~\ref{app:web}). Agreement of its label maps with those of the reference implementation was
measured on the 89 test examinations, and time per examination on a fixed set of 10 of them on a laptop
without a discrete GPU (MacBook Air, M4; Apple) and on a mobile phone (iPhone 16 Pro; Apple).

\subsection{Local Cohort}

All models were also applied to 489 randomly sampled CT examinations in 476 adults (median age, 63 years; range, 19 to $\geq$90 years; 246 female), acquired without
intravenous contrast material as the CT component of whole-body PET/CT at one academic medical center between
2013 and 2023, none used for training or model selection. The output of the
TotalSegmentator 1.5 mm configuration was the reference standard. The SegLite-CT 3 mm network was tested for
non-inferiority to the TotalSegmentator 3 mm model in Dice and NSD against this reference, and structure
volumes were tested for equivalence with those of the reference (Appendix~\ref{app:external}).

\subsection{Statistical Analysis}

Three comparisons were performed: (1) SegLite-CT 3 mm with TotalSegmentator 3 mm, tested for non-inferiority;
(2) SegLite-CT 1.5 mm with TotalSegmentator 3 mm, tested for superiority; and (3) SegLite-CT 1.5 mm with TotalSegmentator
1.5 mm, tested for non-inferiority. Non-inferiority (margin,
0.02) and superiority were tested with one-sided Wilcoxon signed-rank tests of the per-examination
differences, with Holm adjustment for the six tests (two metrics in three comparisons); adjusted
$P < .025$ was considered to indicate a significant difference. Differences are reported with 95\% CIs
from 2000 bootstrap resamples of the examinations. Structure volumes were considered equivalent if the
90\% CI of the mean relative difference lay within $\pm 5\%$ (Appendix~\ref{app:stats}).

\section{Results}

\subsection{Dataset Characteristics}

The 1228 examinations comprised 1082 training, 57 validation, and 89 test examinations
(Table~\ref{tab:data}). In the test partition, mean age was 62 years $\pm$ 17 (SD), 46 of 89 patients
(52\%) were male, and 58 of 89 examinations (65\%) used scanners of one manufacturer.

\subsection{Trunk Width}

Validation Dice at 30{,}000 iterations increased with trunk width, by progressively smaller amounts: 0.817,
0.829, 0.834, and 0.838 for 64, 96, 128, and 160 channels (2.0, 4.2, 7.3, and 11.4 million parameters;
Table~\ref{tab:sweep}). The narrowest width within 0.01 of the highest validation Dice was 96 channels,
which was selected and trained to completion.

\subsection{Comparison 1: SegLite-CT 3 mm and TotalSegmentator 3 mm}

\begin{figure}[tbp]
\centering
\includegraphics[width=\linewidth]{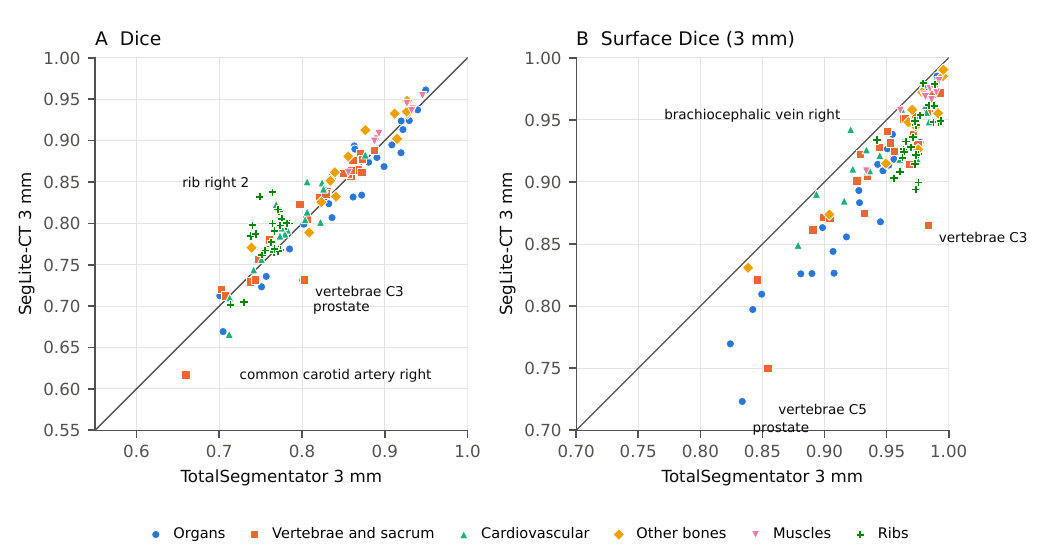}
\caption{Per-structure accuracy of the SegLite-CT 3 mm network against the TotalSegmentator 3 mm model on the
89 test examinations. Each point is one of 117 structures (mean over the examinations in which it is
present); color and marker shape indicate the anatomic group. Points on the diagonal indicate equal
accuracy. (A) Dice coefficient. (B) Normalized surface Dice at 3 mm tolerance. The structures with the
three largest decreases and the largest increase are labeled.}
\label{fig:structures}
\end{figure}

\begin{figure}[tbp]
\centering
\includegraphics[width=0.92\linewidth]{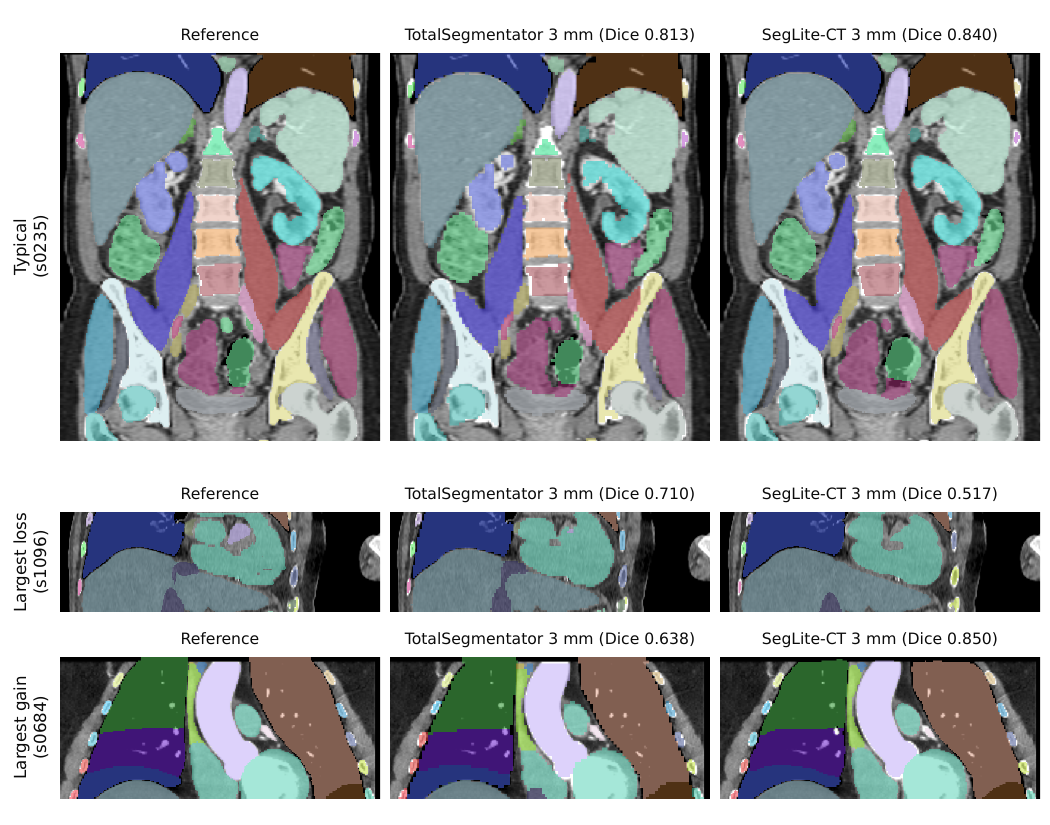}
\caption{Coronal sections of three test examinations with the reference labels, the TotalSegmentator 3 mm
output, and the output of the SegLite-CT 3 mm network overlaid in color (window 400 HU, level 40 HU; patient
right is on image left). Rows show the examination with median Dice among those containing at least 40
structures, and the examinations with the largest decrease and the largest increase in mean Dice relative
to TotalSegmentator. The mean Dice of each examination is given above the panel; colors identify
structures and are assigned arbitrarily.}
\label{fig:cases}
\end{figure}

On the 89 test examinations, the SegLite-CT 3 mm network achieved a mean Dice of \propDice{} compared with
\origDice{} for TotalSegmentator 3 mm (difference, \propDiceDiff{}; 95\% CI: \propDiceCI{}) and was
non-inferior ($P < .001$). Its mean NSD was \propNSD{} compared with \origNSD{}
(difference, \propNSDDiff{}; 95\% CI: \propNSDCI{}) and non-inferiority was not shown ($P > .99$; Table~\ref{tab:main}). By anatomic group, Dice was higher for the
ribs, muscles, other bones, and cardiovascular structures, equal for the vertebrae, and lower for the
organs, whereas NSD was lower in every group, by 0.014 for the muscles and by 0.043 for the organs
(Table~\ref{tab:groups}; Fig.~\ref{fig:structures}). Representative examinations are shown in
Figure~\ref{fig:cases}. The SegLite-CT 3 mm network processed an examination in a median of \propTimeMed{} s compared with
\origTimeMed{} s.

\begin{table}[tbp]
\centering
\caption{Comparison on the 89 test examinations. Dice and normalized surface Dice (NSD) are means over 117
structures at native resolution; differences are from the TotalSegmentator 3 mm model,
with 95\% CIs. Time is the median per examination, end to end, on one NVIDIA TITAN V; memory is the maximum
allocated on the GPU.}
\label{tab:main}
\scriptsize
\setlength{\tabcolsep}{2.5pt}
\begin{tabular}{lccccccc}
\toprule
Model & Parameters & Dice & Difference & NSD, & Difference & Time & Memory \\
 & ($\times 10^6$) & & (95\% CI) & 3 mm & (95\% CI) & (s) & (GB) \\
\midrule
TotalSegmentator 3 mm & \origParams & \origDice & Reference & \origNSD & Reference & \origTimeMed & \origMemMax \\
SegLite-CT 3 mm & \propParams & \propDice & \propDiceDiff{} (\propDiceCI) & \propNSD & \propNSDDiff{} (\propNSDCI) & \propTimeMed & \propMemMax \\
SegLite-CT 1.5 mm & \fineParams & \fineDice & $+0.035$ ($0.028$ to $0.043$) & \fineNSD & $-0.026$ ($-0.034$ to $-0.019$) & \fineTimeMed & \fineMemMax \\
TotalSegmentator 1.5 mm & 443 & \fullDice & $+0.123$ ($0.118$ to $0.130$) & \fullNSD & $+0.024$ ($0.019$ to $0.030$) & \fullTimeMed & \fullMemMax \\
\bottomrule
\end{tabular}
\end{table}

\begin{table}[tbp]
\centering
\caption{Mean Dice and normalized surface Dice (NSD, 3 mm tolerance) by anatomic group on the 89 test
examinations for TotalSegmentator 3 mm (TS) and the SegLite-CT 3 mm network.}
\label{tab:groups}
\small
\begin{tabular}{lccccc}
\toprule
 & & \multicolumn{2}{c}{Dice} & \multicolumn{2}{c}{NSD} \\
\cmidrule(lr){3-4}\cmidrule(lr){5-6}
Group & Structures & TS & SegLite-CT & TS & SegLite-CT \\
\midrule
Organs & 24 & 0.784 & 0.768 & 0.844 & 0.801 \\
Vertebrae and sacrum & 26 & 0.802 & 0.802 & 0.937 & 0.903 \\
Cardiovascular & 18 & 0.794 & 0.804 & 0.946 & 0.926 \\
Other bones & 13 & 0.864 & 0.875 & 0.960 & 0.937 \\
Muscles & 10 & 0.914 & 0.924 & 0.979 & 0.965 \\
Ribs & 24 & 0.761 & 0.784 & 0.973 & 0.935 \\
\bottomrule
\end{tabular}
\end{table}

\subsection{Comparison 2: SegLite-CT 1.5 mm and TotalSegmentator 3 mm}

With the detail stage, mean Dice was \fineDice{} compared with \origDice{}
for TotalSegmentator 3 mm (difference, $+0.035$; 95\% CI: $0.028$, $0.043$), which was superior
($P < .001$). Mean NSD was \fineNSD{} compared with
\origNSD{} (difference, $-0.026$; 95\% CI: $-0.034$, $-0.019$); neither superiority nor non-inferiority
was shown ($P = .97$ for non-inferiority). Relative to
the SegLite-CT 3 mm network, the detail stage of SegLite-CT 1.5 mm raised Dice by 0.030 (95\% CI: 0.028, 0.032) and NSD by 0.005
(95\% CI: 0.003, 0.007). The detail stage added 0.024 million parameters (Table~\ref{tab:main}).

\subsection{Comparison 3: SegLite-CT 1.5 mm and TotalSegmentator 1.5 mm}

TotalSegmentator 1.5 mm achieved a mean Dice of \fullDice{} and a mean NSD of \fullNSD{} at 3 mm and
\fullNSDfine{} at 1.5 mm tolerance. With the detail stage, the SegLite-CT network was lower in Dice by 0.088
(95\% CI: 0.080, 0.097), in NSD at 3 mm tolerance by 0.050 (95\% CI: 0.042, 0.059), and in NSD at 1.5 mm
tolerance (\fineNSDfine{}) by 0.088 (95\% CI: 0.079, 0.098); non-inferiority was not shown for any of the
three ($P > .99$). The difference in Dice was largest for
the vertebrae (0.83 vs 0.95) and smallest for the muscles (0.93 vs 0.97).

\subsection{Time and Memory Without a GPU and in the Web Browser}

\begin{figure}[tbp]
\centering
\includegraphics[width=0.9\linewidth]{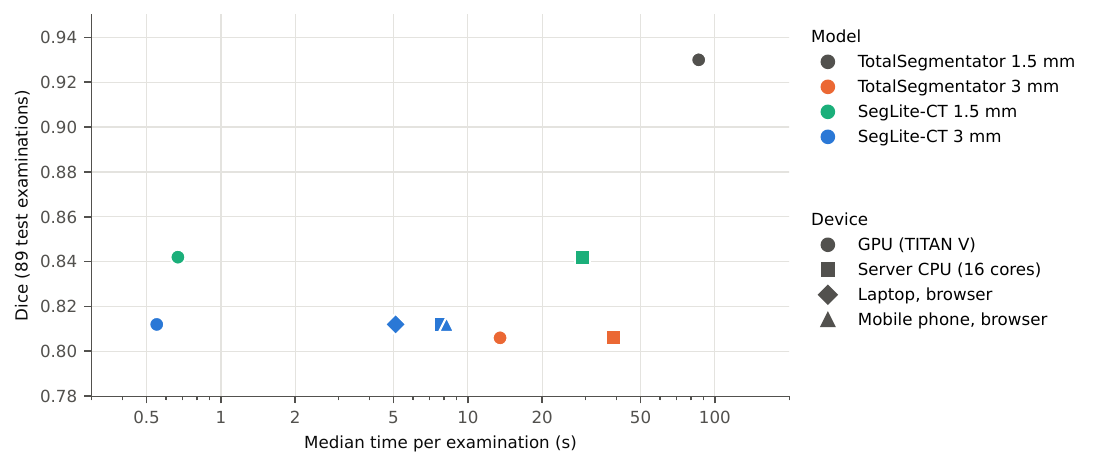}
\caption{Dice on the 89 test examinations against the median time per examination, by model and device.
Times in the browser are for a fixed set of 10 test examinations.}
\label{fig:speed}
\end{figure}

\begin{figure}[tbp]
\centering
\includegraphics[width=0.8\linewidth]{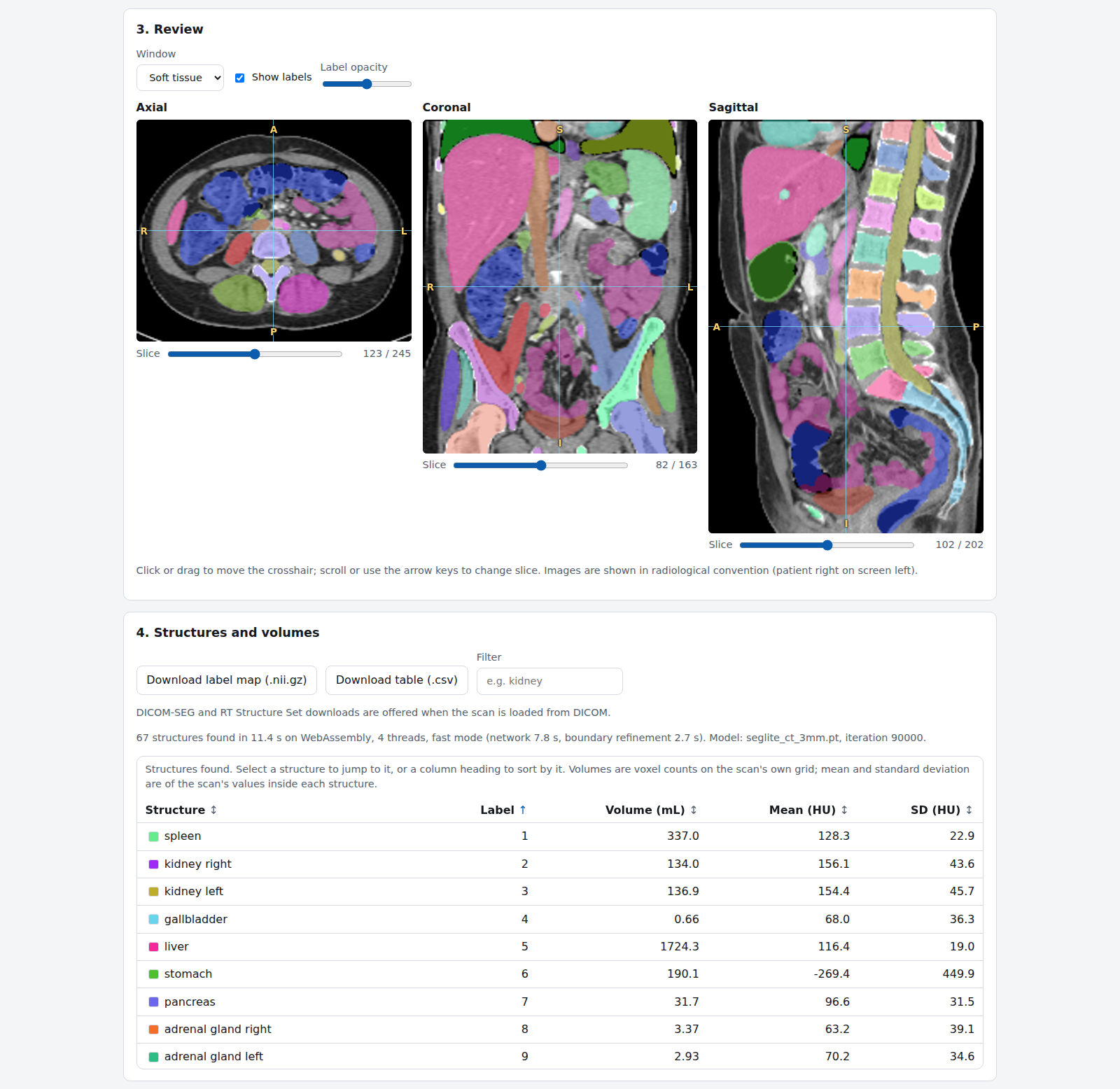}
\caption{The browser implementation of the SegLite-CT 3 mm network after processing one test examination: the
label map over the images in three planes, and the table of structure volumes and attenuation. Images
are read and processed on the user's device; the time shown is that of the computer on which the
screenshot was taken.}
\label{fig:web}
\end{figure}

With the GPU disabled, the median time per examination was 7.8 s (IQR, 5.2--10.1 s) for the SegLite-CT 3 mm
network, 29.1 s (IQR, 17.2--44.5 s) for the SegLite-CT 1.5 mm network, and 38.8 s (IQR, 26.5--59.6 s) for the
TotalSegmentator 3 mm model; peak memory was 2.9, 6.0, and 11.7 GB, respectively
(Table~\ref{tab:devices}). No examination failed. In the browser, the fixed set of 10 examinations was processed completely on the mobile phone and the laptop. The median time per examination was 8.2 s (range,
5.6--13.8 s) on the mobile phone with four threads and 4.8, 5.1, and 5.8 s on the laptop with eight threads in
three browsers (Safari, Chrome, and Firefox). On the same laptop, the reference implementation in PyTorch with four CPU threads took a median of 3.4 s for the SegLite-CT 3 mm network and 15.7 and 19.2 s in two runs for the SegLite-CT 1.5 mm network. On the 89 test
examinations, all of which the browser pipeline processed, its label maps differed from those of the
reference implementation in 157\,046 of 1.68 billion voxels (0.009\%; median Dice per examination,
0.9994; range, 0.944--0.9998), and the label maps produced on the mobile phone and in the three browsers on the laptop were identical to
those of the same pipeline on a desktop computer (Table~\ref{tab:devices}). Accuracy and time by model and device are summarized in Figure~\ref{fig:speed}, and the page is shown in Figure~\ref{fig:web}.

\begin{table}[tbp]
\centering
\caption{Time and peak memory per examination by device: on the 89 test examinations for the GPU and the
CPU, and on the fixed set of 10 of them for the laptop and the mobile phone. Time is the median, end to end. For the browser, agreement is the mean Dice between the label map produced in the browser
and that of the reference implementation; time excludes the first examination, and memory is the WebAssembly memory of the runtime, which does not include the arrays held by the page itself. \textsuperscript{a}Two runs.}
\label{tab:devices}
\footnotesize
\setlength{\tabcolsep}{4pt}
\begin{tabular}{llccc}
\toprule
Device & Model and runtime & Time (s) & Memory (GB) & Agreement \\
\midrule
NVIDIA TITAN V (12 GB) & TotalSegmentator 3 mm & \origTimeMed & \origMemMax & -- \\
 & SegLite-CT 3 mm & \propTimeMed & \propMemMax & -- \\
 & SegLite-CT 1.5 mm & \fineTimeMed & \fineMemMax & -- \\
Intel Xeon Silver 4110 & TotalSegmentator 3 mm & 38.8 & 11.7 & -- \\
 & SegLite-CT 3 mm & 7.8 & 2.9 & -- \\
 & SegLite-CT 1.5 mm & 29.1 & 6.0 & -- \\
MacBook Air (Apple M4) & SegLite-CT 3 mm, PyTorch & 3.4 & -- & -- \\
 & SegLite-CT 1.5 mm, PyTorch & 15.7--19.2\textsuperscript{a} & -- & -- \\
 & SegLite-CT 3 mm, browser (Safari) & 4.8 & 0.61 & 0.9994 \\
 & SegLite-CT 3 mm, browser (Chrome) & 5.1 & 0.61 & 0.9994 \\
 & SegLite-CT 3 mm, browser (Firefox) & 5.8 & 0.61 & 0.9994 \\
iPhone 16 Pro & SegLite-CT 3 mm, browser (Safari) & 8.2 & 0.61 & 0.9994 \\
\bottomrule
\end{tabular}
\end{table}

\subsection{Equivalence With TotalSegmentator on the Local Cohort}

All 489 examinations were processed by every model without failure. Against the TotalSegmentator 1.5 mm reference, the SegLite-CT 3 mm network had a Dice of 0.804 (95\% CI: 0.801,
0.807) and the TotalSegmentator 3 mm model 0.821 (95\% CI: 0.818, 0.823); the difference was $-0.017$
(95\% CI: $-0.018$, $-0.015$), which was non-inferior at the margin of 0.02 ($P < .001$), and Dice was
higher with the SegLite-CT 3 mm network in 41 of 489 examinations (8\%). NSD was 0.872 versus 0.920 (difference,
$-0.049$; 95\% CI: $-0.050$, $-0.047$; non-inferiority not shown). The SegLite-CT 1.5 mm network had a Dice of
0.820 (95\% CI: 0.817, 0.824), non-inferior to the TotalSegmentator 3 mm model (difference, $0.000$;
95\% CI: $-0.002$, $0.001$; $P < .001$), and an NSD of 0.883 (difference, $-0.037$; 95\% CI: $-0.039$,
$-0.036$; non-inferiority not shown). Results without the body crop are given in Appendix~\ref{app:ablation}.

Volumes met the equivalence criterion for 40 of 117 structures with the SegLite-CT 3 mm network, 51 with the SegLite-CT
1.5 mm network, and 81 with the TotalSegmentator 3 mm model; the median over structures of the absolute
mean relative difference was 8.6\%, 4.5\%, and 2.2\%.

\section{Discussion}

Whole-body segmentation of CT has required a GPU and a pipeline of large U-Nets.
In this study, a dilated-convolution network with \propParams{} million parameters was non-inferior to
the TotalSegmentator 3 mm model in Dice on the public test set (\propDice{} vs \origDice{}) and on 489 local examinations scored against the output of
TotalSegmentator 1.5 mm (0.804 vs 0.821), whereas its normalized surface Dice was lower on both
(\propNSD{} vs \origNSD{} and 0.872 vs 0.920). It processed an examination in a median of
\propTimeMed{} s compared with \origTimeMed{} s, in 7.8 s without a GPU, and in
8.2 s in a web browser on a mobile phone. It did not reach the accuracy of the 1.5 mm configuration of
TotalSegmentator (Dice, \fineDice{} vs \fullDice{}).

The architecture belongs to a family that predates the dominance of the U-Net in medical imaging. Dilated
context modules \cite{yu2016}, atrous convolution \cite{chen2018}, and dilated residual networks
\cite{yu2017} trade downsampling for dilation, and compact dilated networks were applied to volumetric
brain images with well under one million parameters \cite{li2017,kamnitsas2017,fedorov2017}. Those
networks addressed a single organ at a fixed field of view, and later work on efficient CT segmentation
addressed the abdomen \cite{ma2022flare}, whereas whole-body models have grown larger
\cite{huang2023stunet,he2025vista3d}. Segmentation within the browser has been shown for brain MRI
\cite{masoud2023brainchop}. Our results indicate that the design extends to 117 structures across the body, provided that the
network is applied to the body and not to the whole field of view. They are consistent with the finding
that newer architectures rarely improve on a well-configured U-Net \cite{isensee2024}: the compact
network matched a U-Net of twelve times its size at the same resolution and fell short of the
configuration with more resolution and capacity. Note that alternative approaches for low-memory whole-body segmentation have been proposed with reported memory usage of 5.9 GB at 3 mm and 28.7 GB at 1.5 mm
\cite{monaiwholebody}.

The difference from the 1.5 mm configuration of TotalSegmentator is, in our view, a matter of capacity
and resolution rather than a limit of the architecture. In the width sweep, validation Dice rose with
every increase in width, from 0.817 at 2.0 million parameters to 0.838 at 11.4 million, by progressively
smaller amounts, and the width we selected was the narrowest within 0.01 of the best, not the most
accurate. TotalSegmentator reaches its accuracy at
1.5 mm with five networks of approximately 89 million parameters each. We therefore expect that the
usual relationship between scale and accuracy holds here, and that wider networks trained at 1.5 mm
would approach the accuracy of that configuration; we did not test this as the focus was to enable models that could readily run on a CPU and mobile devices. The detail
stage of SegLite-CT 1.5 mm remained within these constraints, and it raised Dice by 0.030 at the cost of 24{,}000
parameters and 0.1 s.

The contribution of this work is a demonstration that whole-body labels can be computed on the device on which images are
acquired or viewed, not on a separate server. The SegLite-CT 3 mm network needed a few seconds and less than
3 GB of memory on a processor without a GPU, a budget that is available on a scanner console, a reading
workstation, a laptop, and a mobile phone. Labels computed from a web browser require no installation and no network
connection, and the images do not leave the device. On such a device they could support functions that
now depend on a separate system, such as planning of the scan range, organ-specific dose estimation, and
measurement of organ volumes at interpretation, and the small footprint leaves room for other
models on the same hardware. The energy drawn by the GPU per examination was a median of 0.008 Wh for SegLite-CT 3 mm, compared with 0.17 Wh for TotalSegmentator 3 mm and 1.25 Wh for the 1.5 mm configuration (Appendix~\ref{app:cpu}). Accuracy at the level of the 3 mm model may be
sufficient for locating structures and for the volumes of large organs and driving downstream workflows. Where boundary accuracy matters, the 1.5 mm configuration of TotalSegmentator remains the
appropriate tool.

This study had limitations. First, accuracy was measured on one public dataset dominated by one manufacturer. On the local cohort the reference standard was the output of TotalSegmentator
rather than manual annotation, so the analysis measures agreement with TotalSegmentator, not
accuracy against an independent reference. On that cohort Dice was 0.017 lower than that of the TotalSegmentator 3 mm model. Second, the comparators were trained on more examinations than are public. Third,
boundary accuracy was lower than that of TotalSegmentator at both resolutions. Fourth, time and memory were measured on one device of each kind, and in the browser on 10
examinations; the browser implementation runs the 3 mm network only and does not process examinations
above 9 million voxels at 3 mm. Fifth, the networks were trained on the reference labels alone;
distillation from the 1.5 mm models \cite{hinton2015} was not tested.

In conclusion, a compact dilated-convolution network segmented 117 structures in CT with overlap non-inferior to the TotalSegmentator 3 mm model and slightly lower boundary accuracy, achieving inference times of under 1 second on a GPU and on the order of seconds without one, even within a web browser on a mobile phone. The availability of compact, efficient, and highly portable models for whole-body segmentation can reduce computational and infrastructure barriers to adoption, enable privacy-preserving on-device processing without reliance on dedicated computing infrastructure or cloud services, and extend access to advanced image analysis in resource-constrained environments. These capabilities can facilitate broader integration into clinical and research workflows and support large-scale opportunistic extraction of quantitative imaging biomarkers from routinely acquired CT examinations.

\FloatBarrier
\section*{Data and Code Availability}

The dataset is publicly available \cite{tsdataset}. Code, trained weights, and the per-examination results
on the public test partition are available at  \url{https://github.com/uw-rad-mitrp/seglite-ct}; the browser implementation is at \url{https://uw-rad-mitrp.github.io/seglite-ct/}.

\section*{Acknowledgments}

We thank Tyler Bradshaw and Danyal Maqbool for providing access to the local dataset of whole body CT
scans. This study received no funding. The software and a draft of this manuscript were prepared with the
assistance of a large language model (Claude, Anthropic); the author reviewed the content and takes
responsibility for it.

\bibliographystyle{unsrtnat}
\bibliography{main}

\clearpage
\appendix
\renewcommand{\thesection}{E\arabic{section}}
\renewcommand{\thetable}{E\arabic{table}}
\renewcommand{\thefigure}{E\arabic{figure}}
\setcounter{table}{0}
\setcounter{figure}{0}
\renewcommand{\theHtable}{E\arabic{table}}
\renewcommand{\theHfigure}{E\arabic{figure}}
\begin{center}{\Large\bfseries Supplement: Extended Methods and Results}\end{center}

\section{Preprocessing and Architecture of the 3 mm Network}
\label{app:arch}

Each examination was reoriented to a canonical (right--anterior--superior) orientation. For the 3 mm
network it was resampled to 3 mm isotropic voxels, the working resolution of the TotalSegmentator 3 mm
model: images were smoothed with a Gaussian kernel ($\sigma$ of 0.5 input voxels for the two-fold
reduction) and resampled trilinearly, and labels were resampled by trilinear interpolation of one-hot maps
followed by the argmax. Intensities were clipped to $[-1024, 1500]$ HU and standardized with a fixed mean
of $-370$ HU and SD of 436.6 HU. The same resampling code is used for training and for inference.

The network (Fig.~\ref{fig:arch}) has three resolution levels. A single $3\times3\times3$ convolution with
16 channels operates at full (3 mm) resolution; a strided convolution and one residual block with 32
channels operate at one-half resolution; and a trunk of eight residual blocks operates at one-quarter resolution, with a number of
channels selected by the width sweep (Appendix~\ref{app:sweep}). Each trunk block contains two $3\times3\times3$ convolutions with a common
dilation rate, and the rates follow the schedule 1, 2, 3, 5, 8, 5, 2, 1, chosen without common factors
between successive rates to avoid the gridding artifact of repeated equal dilations \cite{wang2018}. The
trunk alone has a receptive field of 109 voxels at one-quarter resolution, approximately 1.3 m. Two
lightweight upsampling steps (a $1\times1\times1$ convolution, trilinear upsampling, and addition or
concatenation of the skip feature) return to full resolution, where one $3\times3\times3$ convolution
produces a 24-channel feature map. A $1\times1\times1$ convolution maps these features to 118 logits (117
structures and background). All convolutions except the classifier are followed by instance normalization
\cite{ulyanov2016} and a leaky rectified linear unit. Only two $3\times3\times3$ convolutions therefore
run at full resolution, and all wide layers run on 64-fold fewer voxels. With the selected width the
network has \propParams{} million parameters.

\section{Memory-Bounded Loss and Inference for 118 Classes}
\label{sec:memory}

With 118 output channels, the logits of one training crop occupy several gigabytes, and those of a whole
examination at native resolution more than ten. Three choices avoid ever materializing them; all rely on
the classifier being a linear $1\times1\times1$ convolution.

\emph{Slab-wise loss.} During training the classifier and the loss are evaluated on slabs of eight voxels
along one axis under gradient checkpointing \cite{chen2016}. Each slab returns only the summed
cross-entropy and the per-class sums needed for the Dice term, so the Dice term remains exact over the
whole crop.

\emph{Slab-wise head.} At inference the full-resolution head (upsampling, concatenation, convolution, and
normalization) is evaluated in slabs with a two-voxel halo. The instance-normalization statistics are
accumulated across slabs and applied in place, which reproduces the single-pass result to within
floating-point error.

\emph{Boundary-only upsampling.} The label map is required on the native grid, not the working grid.
Because the classifier is linear, the argmax of trilinearly upsampled logits equals the argmax of the
classifier applied to trilinearly upsampled features. Furthermore, where the eight working-resolution
voxels surrounding a native voxel carry the same label, interpolation cannot change the winning class, so
that label is copied. Only native voxels adjacent to a label boundary are refined, by interpolating the
24-channel features at exactly those points and classifying them. The result is identical to upsampling
all 118 logit channels.

The networks are applied to the bounding box of the voxels above $-500$ HU, enlarged by 20 mm, and
the labels are placed back into the full grid (Appendix~\ref{app:ablation}). Each examination is processed in a single pass over the whole 3 mm volume; volumes above $24\times10^6$
voxels fall back to overlapping tiles. Examinations smaller than $112\times112\times128$ voxels at 3 mm are
centered in air of that size before the forward pass, because the statistics of the instance-normalization
layers depend on the proportion of air in the field of view.

\section{Training of the 3 mm Network}
\label{app:training}
\label{sec:training}

The network was trained from scratch on the reference labels with the sum of cross-entropy and soft Dice
losses (batch Dice over the 117 foreground classes), plus a cross-entropy term with weight 0.4 on an
auxiliary classifier attached to the trunk output. No teacher model, pretrained weights, or additional
data were used. Optimization used AdamW \cite{loshchilov2019} (weight decay $10^{-4}$, peak learning rate
$10^{-3}$), a 500-iteration linear warm-up, cosine decay of the learning rate to 1\% of its peak over
\propIters{} iterations, a batch of two crops of $128\times112\times144$ voxels, mixed precision,
gradient-norm clipping at 5, and an exponential moving average of the weights (decay 0.999)
\cite{polyak1992}, which was used for evaluation. Weights were initialized at random with the default scheme of PyTorch, without pretraining; the last convolution of the detail stage was initialized to zero. No ensembling and no test-time augmentation were used.

Augmentation was performed on the GPU: rotation of up to $20^\circ$ about each axis and isotropic scaling
by 0.75--1.3 (each with probability 0.4), additive Gaussian noise, brightness, contrast, and gamma
changes, and simulated low resolution. Mirroring was not used because left and right structures carry
different labels. To reduce the dependence on the field of view, 15\% of iterations used a smaller crop
(one-half, five-eighths, or three-quarters of the nominal size per axis) and 15\% of crops were truncated
to a random box covering 40\%--100\% of each axis, with the remainder set to air.

Half of the crops were positioned at random and half were centered on a voxel of a sampled structure. For
the latter, the structure was drawn uniformly from the 117 structures, and an examination containing it
was then drawn uniformly from the training partition, so that rare and small structures are seen as often
as common ones. A soft centerline Dice term \cite{shit2021} with weight 0.3 and three
skeletonization iterations was added for six classes drawn at each iteration from the 16 arterial and
venous classes. The final checkpoint was used. Training took \propTrainHours{} hours on one 12 GB GPU
(NVIDIA TITAN V) and required 6.8 GB.

\section{Width Sweep and Selection of the Width}
\label{app:sweep}

To determine how accuracy and cost depend on the capacity of the trunk, networks with 64, 96, 128, and 160
trunk channels are trained with the recipe and the \propIters{}-iteration learning-rate schedule of
Appendix~\ref{app:training} and stopped at 30{,}000 iterations. The networks
are compared on validation Dice at matched iterations and, for description, on test Dice and NSD. Because the comparison is made one-third of the way through the schedule, it ranks the widths; it
does not estimate the accuracy each would reach if trained to completion. The width carried forward is the
narrowest one whose validation Dice at 30{,}000 iterations is within 0.01 of the highest. Only that network
is continued, from its 30{,}000-iteration state, to the end of the schedule; it is the SegLite-CT 3 mm network. The test partition plays no part in the selection.

\begin{table}[h]
\centering
\caption{Width sweep at 30{,}000 iterations under one recipe and learning-rate schedule. Validation Dice is
on the 3 mm grid; test metrics are at native resolution. NSD = normalized surface Dice (3 mm).}
\label{tab:sweep}
\small
\begin{tabular}{lcccc}
\toprule
Trunk & Parameters & Validation & Test & Test \\
channels & ($\times 10^6$) & Dice & Dice & NSD \\
\midrule
64 & 2.0 & 0.817 & 0.790 & 0.879 \\
96\textsuperscript{a} & 4.2 & 0.829 & 0.800 & 0.887 \\
128 & 7.3 & 0.834 & 0.803 & 0.893 \\
160 & 11.4 & 0.838 & 0.808 & 0.899 \\
\multicolumn{5}{l}{\footnotesize \textsuperscript{a}Selected: the narrowest width within 0.01 of the highest validation Dice.} \\
\bottomrule
\end{tabular}
\end{table}

\section{The 1.5 mm Network}
\label{app:fine}

The 1.5 mm network adds a detail stage to the trained 3 mm network (dashed boxes in Fig.~\ref{fig:arch}).
The examination at 1.5 mm is passed through one $3\times3\times3$ convolution with 8 channels. The
24-channel features of the 3 mm network are upsampled trilinearly to 1.5 mm, concatenated with these, and
passed through one $3\times3\times3$ convolution with 24 channels and a linear $1\times1\times1$
classifier with 118 outputs. Both new convolutions are followed by a leaky rectified linear unit and by no
normalization layer, so the stage can be evaluated in slabs in one pass and adds no dependence on the
field of view. Examinations with native spacing other than 1.5 mm are resampled to 1.5 mm for this stage,
and the boundary-only upsampling of Appendix~\ref{sec:memory} returns the labels to the native grid.

\emph{Training.} The 3 mm network is initialized from the trained weights. A crop of
$128\times112\times144$ voxels at 3 mm is passed through it, and the detail stage is applied to a random
sub-crop of $192\times160\times192$ voxels at 1.5 mm inside the same region, so that the context branch
sees a wider field than the detail branch. The loss is the slab-wise cross-entropy and Dice loss on the
1.5 mm sub-crop against the native labels, plus the centerline term. Training has two phases: 20{,}000
iterations in which only the detail stage is trained (peak learning rate $10^{-3}$), and 40{,}000
iterations in which all weights are trained (peak learning rate $10^{-4}$), each with the warm-up, cosine
decay, augmentation, and sampling of Appendix~\ref{app:training}.

\section{Time and Memory With the GPU Disabled}
\label{app:cpu}

The SegLite-CT 3 mm and 1.5 mm networks and the TotalSegmentator 3 mm model are run on the 89 test examinations
with the GPU disabled, on the CPU of the same server (Intel Xeon Silver 4110, 2.1 GHz, 16 cores, 16 threads used by PyTorch 2.12; 61.5 GB of memory; Ubuntu 26.04), with
no other job running. Time is measured as on the GPU, from the path of the input file to the label map in
memory with the weights reloaded for every examination, and memory as the peak resident set size of the
process.

All 89 examinations were processed by the three models.

\emph{Energy.} The energy drawn by the GPU is read from the counter of the graphics card (NVIDIA Management
Library) before and after each examination, for 20 test examinations per model after one
warm-up examination, with no other job on the card (idle draw, 27 W). It includes the idle draw of the card while the processor
prepares the input and excludes the energy of the processor and the rest of the system. The median was
0.008 Wh for SegLite-CT 3 mm, 0.012 Wh for SegLite-CT 1.5 mm, 0.17 Wh for TotalSegmentator 3 mm, and 1.25 Wh for
TotalSegmentator 1.5 mm.

\section{Browser Implementation}
\label{app:web}

\emph{Implementation.} The SegLite-CT 3 mm network is exported to three ONNX graphs with
single-precision weights (\webFile{} MB in total): the network up to the full-resolution head, the head,
and the linear classifier with the argmax. They are executed by ONNX Runtime Web, on WebAssembly with
threads and vector instructions or on WebGPU, in a worker thread of a static web page. Reorientation,
resampling to 3 mm, intensity normalization, the air padding of small examinations, the slab-wise
evaluation of the head with instance-normalization statistics accumulated across slabs, and the
boundary-only upsampling of Appendix~\ref{sec:memory} are implemented in JavaScript to match the
reference implementation. The page reads one NIfTI file or one DICOM CT series (single- or multi-frame,
uncompressed or compressed) and returns the label map on the grid of the input, a table of the volume
and the mean and SD of attenuation of each structure, and, for DICOM input, a DICOM Segmentation object
and an RT Structure Set that reference the source images. Files are read with the file interface of the
browser; no image data leave the device, and the content security policy of the page restricts it to
its own origin. Examinations above $9\times10^6$ voxels at 3 mm after padding are refused, as the page
does not tile. The 1.5 mm detail stage is not part of the page.

\emph{Agreement.} Each of the 89 test examinations is processed in the browser and by the reference
implementation. Agreement is the Dice coefficient between the two label maps, averaged over the
structures present and then over examinations, and the proportion of voxels whose labels differ; Dice
and NSD of the browser output against the reference labels are also reported. Examinations that the
page refuses or fails to process are counted and listed.

\emph{Time and memory.} So that every device runs the same benchmark, the page includes a benchmark
mode with a fixed set of examinations served with it: the first 10 examinations of the test partition in
order of identifier (1.0 to 4.8 million voxels at 3 mm). On each device (an iPhone 16 Pro, Safari 27.2, four threads; a 2025 MacBook Air with an Apple M4 processor, 16 GB of memory, macOS 27.2, with Safari 27.2, Chrome 158, and Firefox 160, eight threads) and for each backend available on
it, the set is processed in a fixed order, and the time from the start of processing to the label map is
recorded for each examination, separately from the time to download it; the first examination, which
includes the download and compilation of the network, is reported separately from the rest. Peak memory
is recorded where the browser reports it. The output of each examination is compared with that of the
reference implementation, and examinations that fail on a device are counted.

\section{Statistical Analysis}
\label{app:stats}

For each examination, Dice and NSD were averaged over the structures present, and the paired difference
between the SegLite-CT network and the TotalSegmentator model was computed. Non-inferiority was tested with a
one-sided Wilcoxon signed-rank test of the null hypothesis that the median difference is at most
$-0.02$, and superiority with a one-sided Wilcoxon signed-rank test of the null hypothesis that it is at
most zero; the margin of 0.02 was set before the results were obtained. Comparison 3 additionally used
NSD at 1.5 mm tolerance. The signed-rank test was adopted after the results of comparison 1 were known;
it did not change the conclusion of that comparison for either metric. Agreement between the browser and
reference implementations is reported as the Dice coefficient between their label maps and the
proportion of voxels that differ; time and memory are reported descriptively. Equivalence of structure
volumes used two one-sided tests. No sample size was calculated: all 89 examinations of the public test partition and all 489 examinations of the local cohort were analyzed, the only exclusion was that of examinations in patients younger than 18 years from the local sample (Appendix~\ref{app:external}), and no data were missing; a structure absent from the reference of an examination did not contribute to its mean. Networks were implemented in PyTorch 2.12 (Python 3.12), the comparators were run with TotalSegmentator 2.18.0, and analyses used NumPy 2.5.4 and SciPy 1.18.1.

\section{Equivalence With TotalSegmentator on a Local Cohort}
\label{app:external}

\emph{Purpose.} To show that the SegLite-CT networks are equivalent or non-inferior to TotalSegmentator on
examinations from outside the public dataset.

\emph{Cohort.} From a random sample of 500 CT examinations, the 11 examinations in patients younger than 18 years were
excluded, which left 489 examinations in 476 patients (median age, 63 years; range, 19 to $\geq$90 years; 246
female and 230 male; 10 patients had more than one examination), acquired without intravenous contrast
material as the CT component of whole-body PET/CT at a single academic medical center between 2013 and 2023.
Examinations were acquired on five scanner models from one manufacturer (Discovery STE, 198 examinations;
Discovery 710, 134; Discovery MI, 68; Discovery IQ, 59; Discovery LS, 30; GE HealthCare) at a tube voltage of
140 kVp. Images were reconstructed on a
512 $\times$ 512 matrix with a field of view of 700 mm (435 examinations) or 500 mm (54 examinations), a
slice thickness of 5 mm (427 examinations) or 3.75 mm (62 examinations), and a slice spacing of 2.8--4.3 mm (median, 3.3 mm); axial coverage was a median of 978 mm (range, 801--1822 mm).
Images were converted from DICOM to the NIfTI format before analysis, which removes the patient identifiers held in the DICOM header.
No examination of this cohort is used for training or model selection.

\emph{Reference standard.} The label map produced by the default 1.5 mm configuration of TotalSegmentator
version 2.18.0.

\emph{Non-inferiority of the 3 mm network.} Dice and NSD (3 mm tolerance) against the reference are
computed per structure for the SegLite-CT 3 mm network and for the TotalSegmentator 3 mm model, averaged
over the examinations in which the structure is present in the reference, and then over structures. The
SegLite-CT 3 mm network is non-inferior on a metric if the one-sided Wilcoxon signed-rank test of the
per-examination differences (SegLite-CT 3 mm minus TotalSegmentator 3 mm) against a margin of $-0.02$ is
significant, as in the main analysis.

\emph{Equivalence of measurements.} For each structure, the relative difference in volume between the
SegLite-CT network and the reference is computed per examination. Volumes are equivalent if the 90\% CI of
the mean relative difference lies within $\pm 5\%$ (two one-sided tests). The number of structures
meeting this criterion is reported for the SegLite-CT 3 mm and 1.5 mm networks.

\emph{Secondary outcome.} Dice and NSD of the SegLite-CT 1.5 mm network against the reference.

\section{Field of View and the Body Crop}
\label{app:ablation}

The normalization layers of the SegLite-CT networks use the mean and SD of each feature
over the whole volume, so a field of view that is mostly air changes the features of every voxel; a
sliding-window pipeline such as that of TotalSegmentator has no such dependence. To measure the
dependence against manual labels, the 89 test
examinations were padded in-plane with air to a 700 mm field of view, with $-3024$ HU outside the
reconstruction circle. Without the body crop, padding lowered the Dice of the SegLite-CT 3 mm network from 0.812
to 0.771 and that of the SegLite-CT 1.5 mm network from 0.842 to 0.814; with the crop, Dice was 0.810 and 0.842,
and on the examinations as acquired the crop changed Dice and NSD by no more than 0.001
(Table~\ref{tab:ablation}). The crop finds the bounding box of the voxels above $-500$ HU on every second
voxel and enlarges it by 20 mm; neither value was tuned.

In the local cohort, a preliminary run preceded the addition of the body crop to
the pipeline; the results in the main text are those of the final pipeline. Without the crop, Dice
against the TotalSegmentator 1.5 mm reference was 0.788 for the SegLite-CT 3 mm network and 0.824 for the SegLite-CT
1.5 mm network (0.804 and 0.820 with it), and the difference between the SegLite-CT 3 mm network and the
TotalSegmentator 3 mm model was $-0.005$ at 500 mm and $-0.036$ at 700 mm ($-0.003$ and $-0.018$ with
it).

\begin{table}[h]
\centering
\caption{Effect of the body crop on the 89 test examinations at native resolution, as
acquired and after padding with air to a 700 mm field of view.}
\label{tab:ablation}
\small
\begin{tabular}{llcc}
\toprule
 & & \multicolumn{2}{c}{Dice} \\
\cmidrule(lr){3-4}
Examinations & Network & With crop & Without crop \\
\midrule
As acquired & SegLite-CT 3 mm & 0.812 & 0.812 \\
 & SegLite-CT 1.5 mm & 0.842 & 0.842 \\
Padded to 700 mm & SegLite-CT 3 mm & 0.810 & 0.771 \\
 & SegLite-CT 1.5 mm & 0.842 & 0.814 \\
\bottomrule
\end{tabular}
\end{table}

\end{document}